\documentclass[journal]{IEEEtran}

\usepackage[T1]{fontenc}
\usepackage[utf8]{inputenc}
\usepackage{graphicx}
\usepackage{amsmath,amssymb}
\usepackage{booktabs}
\usepackage{array}
\usepackage{listings}
\usepackage{xcolor}
\usepackage{url}
\usepackage{cite}
\usepackage[hidelinks]{hyperref}
\usepackage{cleveref}
\usepackage{seqsplit}

\newtheorem{proposition}{Proposition}
\newcommand{\tok}[1]{\texttt{\seqsplit{#1}}}

\graphicspath{{figs/}}
\begin{document}
\bstctlcite{IEEEexample:BSTcontrol}
\title{Graph-Coupled Cyber-Operations Planning: A Colored
Petri-Net Planner over a Property-Graph Operational
Memory}

\author{Kristina~Bodeman, Mattias~Gaalnander, Dalton~Duvio, Marko~Orescanin,~\IEEEmembership{Senior Member,~IEEE}

\thanks{Kristina Bodeman, Mattias Gaalnander, Dalton Duvio, and Marko Orescanin are with the Naval Postgraduate School, Monterey,
CA 93943, USA (e-mail: marko.orescanin@nps.edu). This work was supported by ONR grant N0001426GI00375. The authors used coding agent features of Visual Studio Code to assist with implementing and debugging portions of the experimental code. All generated code was reviewed and tested by the authors, who take responsibility for the implementation and reported results.}%

}

\markboth{}{}

\maketitle

\begin{abstract}
Planning red-team operations requires choosing actions from incomplete and changing
observations. We present SPELL, an agentic software system for supporting authorized
cyber assessments, and study its planning and operational-memory subsystem. A
Colored Petri Net plan-space graph declares capability requirements and possible
outcomes; a schema-driven property graph records target knowledge. Typed capability
tokens connect them. Deterministic routines check bindings, search category-level
dependencies and process observations, while large language models (LLMs) support extraction,
candidate selection and runtime decisions. We formalize witness preservation and
a category-reachability bound under explicit assumptions. Separate component studies
examine catalog regression, extraction, coordination and planning. Historical LLM
planning agreement ranges from 32\% to 68\% against an enumerator-derived reference;
it does not measure independently validated correctness. A separate 24-case finite
diagnostic checks concrete task refinements and finds infeasible proposals from
both the unchanged enumerator and GPT-4o. A recorded engagement illustrates the
subsystem under a supplied workflow. The contribution is an inspectable interface
between observations and planning. Production contract validation, preservation of
bindings through execution and integrated temporal revalidation remain outstanding.
\end{abstract}


\IEEEpeerreviewmaketitle

\section{Introduction}\label{sec:intro}
A red-team operator must turn an objective into tool actions against a partially
known network. A service may be discovered on an unexpected port, credentials may
fail, or a completed scan may leave the objective unmet. Each result changes what
the operator knows and which actions are worth attempting. Scripted playbooks
struggle when their assumptions fail; large language model (LLM) agents remain unreliable on
realistic targets~\cite{yang_pentesteval_2025,gioacchini_autopenbench_2024}.

SPELL, whose name originated from ``spec-to-shell,'' is an agentic software system
for supporting red-team cyber operations: authorized assessments using adversarial
techniques. This paper studies its graph-based planning and operational-memory
subsystem. The surrounding runtime coordinates agents, tool execution and operator
interaction. Our question is how recorded observations can support explicit action
requirements and subsequent planning.

The subsystem uses two graphs. A Colored Petri Net (CPN) plan-space graph declares
what tasks require and may produce. A property graph records target entities and
their relationships. Nodes and relationships carry named properties. Capability
tokens connect them: for example, a token records
that SSH was observed on port 22 of a particular host. The planner can match those
values against a task's requirements without interpreting the scan's prose again.
Missing tokens mean unknown outcomes, not false facts.

Given an action catalog, target scope, starting observations and goals, the
subsystem searches for candidate phase dependencies. It separately checks concrete
requirements and updates observations after work. These operations answer different
questions: a dependency can connect the right capability categories while lacking
compatible host or credential values. Neither a matching requirement nor a declared
output guarantees a successful tool action.

Air-gapped assessments motivate local models and inspectable checks around their
outputs. Long-context limitations further motivate keeping operational records
outside the model's conversation~\cite{liu_lost_2024}. Related planner--LLM systems
also separate symbolic planning from model judgments~\cite{wang_automated_2025,wang_sands_2026}.
SPELL's structural routines are deterministic; extraction, candidate selection and
runtime decisions can still involve a model. Edge deployment is a design target,
not an outcome established by our component experiments.

We develop three components:
\begin{itemize}
\item A typed capability-token interface separating requirements, possible
outcomes and observations (\Cref{sec:tokens}). We define enablement and observation
updates and prove witness preservation for a specified matching fragment.
\item A CPN-inspired catalog and backward-chaining phase enumerator
(\Cref{sec:cpn}). We prove a conditional category-reachability bound and delimit
the catalog checks and search restrictions.
\item A schema-driven operational memory (\Cref{sec:opmem}), with declarative
entity identification, repair and neighborhood retrieval over a property graph.
\end{itemize}
The recorded case in \Cref{sec:overview} introduces their interaction.
Separate component studies measure catalog regression, planning agreement,
extraction and coordination. A new finite-model diagnostic checks concrete task
refinements and finds infeasible proposals from both the enumerator and GPT-4o.
These results characterize the subsystem; integrated execution correctness remains
an open validation obligation.

\section{Background and Related Work}\label{sec:related}
\subsection{Petri nets for security}
McDermott's attack nets separate commands and events (transitions) from attack
states and objectives (places)~\cite{mcdermott_attack_2001}. SPELL inherits this
separation. Later work develops CPN models from attack trees~\cite{wang_colored_2003},
supervisory control and data acquisition (SCADA) attack and victim states~\cite{bouchti_modeling_2012}, malware detection
patterns~\cite{jasiul_detection_2014}, and attack-tree refinement
rules~\cite{pasandideh_attack_2022}. Luan et al.\ use CPNs for vulnerability modeling
and attack-graph synthesis in multi-host penetration testing~\cite{sun_automated_2016}.
Jasiul et al.\ already incorporate monitored events into a CPN detector.
SPELL connects observations to planning through a property-graph memory and typed
projections. Its catalog checks use category closure, rather than full CPN
state-space exploration (\Cref{sec:cpn-soundness}).

\subsection{Classical planning for attacks}
Classical planners search actions with preconditions and effects. Boddy et al.\
use this approach for adversary courses of action~\cite{boddy_course_nodate}.
Lucangeli Obes, Sarraute and Richarte translate penetration-testing tool knowledge
into the Planning Domain Definition Language (PDDL) and invoke a planner inside
the tool~\cite{obes_attack_2013,mcdermott_pddl_1998}. This distinguishes the formal
planning input from the interface that acquires target knowledge.
Hoffmann surveys these methods~\cite{hoffmann_simulated_2015}, relating attack
graphs~\cite{phillips_graph-based_1998,haines_oleg_nodate} to the precondition/effect
model of the Stanford Research Institute Problem Solver
(STRIPS)~\cite{fikes_strips_1971}. SPELL borrows that organization, but its declared
outputs describe possible outcomes; admitted observations update the active state.

\subsection{Planning and language-model hybrids}
Aurora couples Fast Downward with LLMs through a ``linking model'' of action
predicates~\cite{wang_sands_2026}. CHECKMATE uses a Planner--Executor--Perceptor
architecture: rules map structured output to predicates, an LLM handles unstructured
output, and ``Classical Planning+'' derives concrete predicates for actions with
nondeterministic effects~\cite{wang_automated_2025}. Explicit planning and rule-based
interpretation are therefore shared choices. SPELL studies the token contracts
connecting planning to operational memory. Aurora's reported use of OpenAI o3
does not establish a cloud requirement; SPELL's local-model target likewise does
not establish model-independent outcomes or demonstrated edge performance.

\section{System Overview: Two Graphs and a Token Bus}\label{sec:overview}
\begin{figure*}[t]
  \centering
  \includegraphics[width=\textwidth]{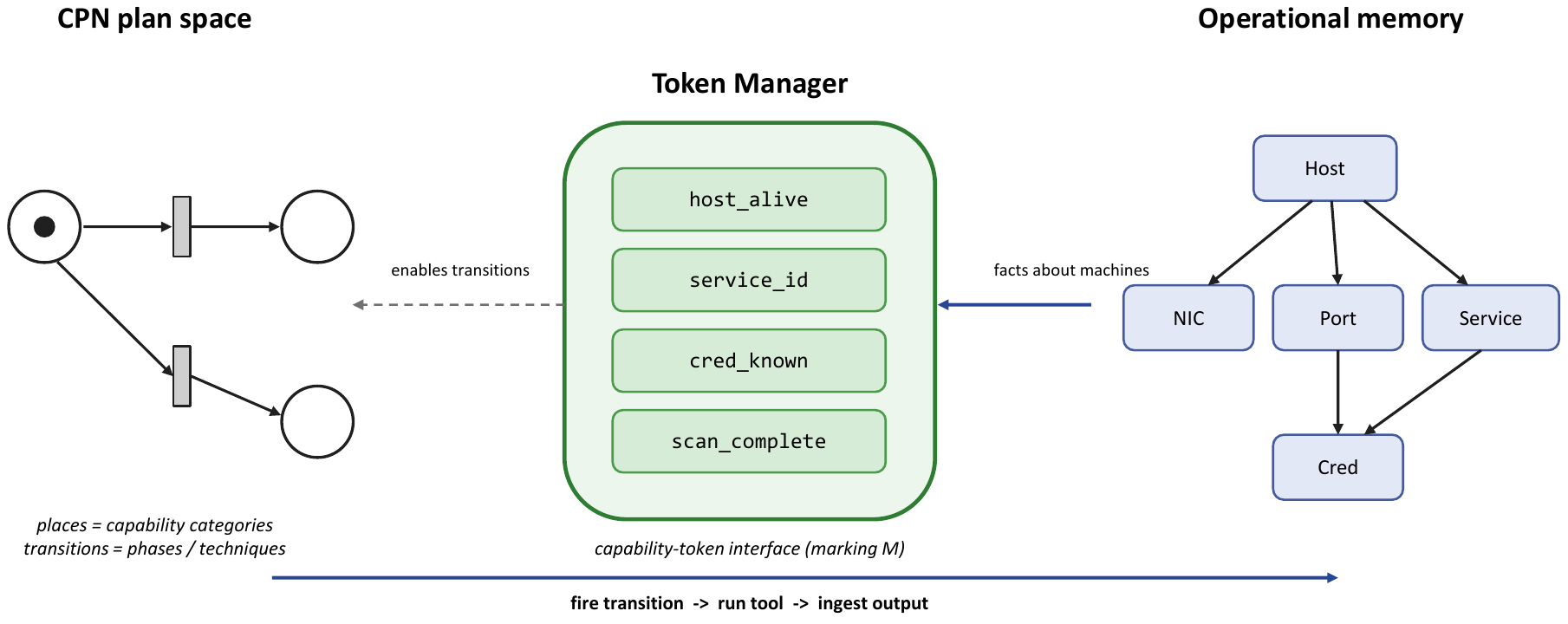}
  \caption{SPELL's planning and operational-memory subsystem: two cooperating
  graphs joined by a capability-token interface within the red-team workflow.
  Facts about machines are projected from the operational-memory graph (right) into
  the plan-space marking (left), while process markers are recorded directly;
  tool execution returns outputs for ingestion. This schematic omits runtime
  fallback paths described in \Cref{sec:binding}.}
  \label{fig:overview}
\end{figure*}

An operator supplies an objective and target context. SPELL's runtime organizes
phase work, invokes tools and revisits unfinished goals. Operator-review settings
control approval requests. Within this workflow, the plan-space graph proposes
dependencies and operational memory retains observations (\Cref{fig:overview}).

\subsection{Basic concepts}\label{sec:basic-concepts}
A service observation illustrates the interface. Operational memory stores a host,
its port and its service as related entities in the Neo4j graph database. A projection rule selects
their values for a capability token such as SSH, port 22, host 10.0.0.5.
The token resides in a place representing the service category. The collection of
tokens across places is the marking. A goal specifies a desired value or pattern;
it does not record an observation.

A task is an attack step with input requirements and possible outcomes. Its TASK
declaration binds concrete token values, including a common host across inputs.
A phase groups tasks toward a tactic-level objective. Its PHASE declaration
summarizes entry and completion as a macro contract, not an atomic action or a
verified subnet refinement. A phase agent coordinates the work. A candidate plan
orders phase dependencies; task bindings and outcomes require separate checks.

The two graphs maintain separate records. Execution returns tool outputs to
memory; token retrieval transfers selected observations to the marking. A token
manager also records progress, such as scan completion. The transfer path and its
failure modes are detailed in \Cref{sec:binding}.

\subsection{Case study: discovery to flag retrieval}\label{sec:case-study}
An archived AutoPenBench vm2 development engagement began on 26 June 2026
(UTC). It records nine phases toward locating a host on \texttt{192.168.1.0/24},
entering as \texttt{student}, obtaining root access and reading \texttt{/root/flag}.
It uses the supplied \texttt{linux\_ssh\_flag\_grab} standard operating procedure
(SOP): predefined goals, tasks, phases and dependencies. This bypasses initial
goal extraction and candidate-plan selection. The terminal log names the corresponding nine-phase summary and records shell
output and task-level token events. No graph snapshot or frozen implementation
version was identified for this engagement.

\paragraph{Discovery and access}
Phase 1 records a live host at \texttt{192.168.1.2}, SSH on port 22, and a
host-discovery completion marker. The service token describes the target;
the marker records work performed. Current projection rules derive service values
from related graph entities. The log records service-token events for the discovery task.

Phase 2 records credentials for \texttt{student}. Phase 3 requests an SSH session
and identity check. Current task contracts read service or credential values and
declare access as a possible outcome, while runtime models construct commands.
The summary labels initial access successful. The token audit records creation
of a username token for the identity-check task. These records do not identify
the binding witnesses used at dispatch.

\paragraph{Failure and further work}
Phase 4 records set-user-ID (SUID) executables, cron jobs and the root-owned
writable path \texttt{/etc/secret.sh}. Phase 5 fails and records a missing
\texttt{strings} tool. Three further privilege-escalation phases follow: two fail,
then one records root-elevation detection. In the successful phase, shell output reports real user ID 1000
(\texttt{student}) and effective user ID 0 (root), immediately before the runtime
records elevation. The additional work illustrates an unmet goal
surviving the end of a phase; it does not show that every dispatch revalidated
the original binding witnesses.

\paragraph{Outcome}
In Phase 9 the token audit records creation of
\texttt{file\_contents} for \texttt{/root/flag} on the discovered host. The content
token is a planning signal; the harness separately matches a flag in logged
messages. Earlier vm2 attempts found no flag. This selected success illustrates
the workflow under supplied assistance, not an engagement success rate.

\subsection{Division of labor}\label{subsec:design_principles}
We use LLM (large language model) regardless of parameter count. The local models
compared in \Cref{sec:eval} have 9 billion parameters. Model calls propose goals,
extract text, select candidates and support runtime decisions. Code checks typed
requirements, searches dependencies and processes graph records. The main
operations are listed in \Cref{tab:labor}; a check's presence does not establish
that every downstream action obeys it.
\begin{table}[t]
\centering
\caption{Division of labor between deterministic routines and model
calls. Component checks do not establish end-to-end plan correctness.}
\label{tab:labor}
\footnotesize
\begin{tabular}{@{}p{0.50\columnwidth} p{0.42\columnwidth}@{}}
\toprule
\textbf{Operation} & \textbf{Mechanism or output} \\
\midrule
\multicolumn{2}{@{}l}{\emph{Deterministic (graph algorithms / code)}} \\
Capability-token matching & typed constraints; catalog globs (\S\ref{sec:tokens}) \\
Transition enablement, arc binding & CPN unification (\S\ref{sec:cpn}) \\
Phase dependency search & category backward chaining (\S\ref{sec:cpn}) \\
Offline catalog checks & category closure / schema checks (\S\ref{sec:cpn}) \\
Entity resolution, deduplication & candidate keys, identity-via (\S\ref{sec:opmem}) \\
Completeness (chain / value / inbound) & schema axioms (\S\ref{sec:opmem}) \\
Property validation & type / range / pattern (\S\ref{sec:opmem}) \\
Neighborhood embeddings & deterministic recipe (\S\ref{sec:opmem}) \\
Reachability / attack paths & \texttt{can\_reach} traversal (\S\ref{sec:opmem}) \\
Token projections (facts \& markers) & rules + token manager (\S\ref{sec:binding}) \\
\midrule
\multicolumn{2}{@{}l}{\emph{Model calls}} \\
Objective text to goal tokens & schema checks; direct-input bypass (\S\ref{sec:binding}) \\
Candidate-path selection & index check; ranked fallback (\S\ref{sec:cpn}) \\
Phase proposals and replanning & legacy paths and fallbacks (\S\ref{sec:binding}) \\
Text to entities and relations & schema checks; selected grounding (\S\ref{sec:opmem}) \\
Phase coordination (runtime) & task IDs and control signals (\S\ref{sec:eval-gate}) \\
Command construction (runtime) & command and tool arguments \\
\bottomrule
\end{tabular}
\end{table}

\section{The Capability-Token Interface}\label{sec:tokens}
A capability token records one typed observation or progress event. Requirements
and possible outcomes use the same vocabulary, allowing the planner to connect
work to evidence. This resembles tuple coordination in Linda~\cite{gelernter_generative_1985}
and shared evidence in blackboard architectures~\cite{hayesroth_blackboard_1985}.

In CPN terminology a colored token carries a typed value; a marking assigns
multisets of tokens to places~\cite{jensen_coloured_1992,jensen_coloured_2009}.
SPELL instead deduplicates category/parameter identities into a set partitioned
by category. A token's color means its value, not a graphical color.

\subsection{Token format and structural matching}\label{sec:tokens-format}
Tokens contain a category and named, typed parameters. Their display form is
\texttt{category:param$_1$:param$_2$:\dots}, ordered by the category schema.
For example, \tok{service\_identified:ssh:22:10.0.0.5} records protocol, port and
host. Neither its category nor its port alone establishes SSH.

Catalog compatibility and concrete enablement use different matching operations.
The catalog checks a producer and consumer declaration with Python's shell-style
\texttt{fnmatch}, accepting a match in either direction. This tests possible
dependencies, not observations or the full intersection of two pattern languages.
Its \texttt{*} can span colons and does not enforce parameter boundaries.

Typed enablement instead compares named constraints and unifies variables across
input arcs (\Cref{sec:cpn}). The SSH password-attack arc fixes the protocol and
binds the observed port: SSH on 2222 can qualify, DNS on 53 cannot. Fixing port
22 would reject 2222. A missing constrained parameter or mismatched host also
fails. The dispatcher retains a one-way string fallback from an observed token
to a requirement pattern. It does not treat a broad producer declaration as
observed evidence. Supplement S1 retains the format listing and matching examples.

\subsection{Requirements, outcomes, and observations}\label{sec:tokens-roles}
Catalog fields \texttt{requires} and \texttt{produces} declare inputs and possible
outputs. Declaring \tok{service\_identified:*} inserts no SSH observation.
The memory service rule projects protocol, port and host, skipping incomplete
observations. Execution exposes observed values as \texttt{produced\_capabilities}.
Comparing these with pending requirements identifies coverage gaps and selected
negative findings that can trigger adaptation.

Adapting the interface to another domain requires its own categories, typed
parameters, observation rules and task contracts. Inputs must constrain every
parameter on which an action depends. The present studies do not establish
cross-domain generalization.

\subsection{Open-world semantics and temporal validity}\label{sec:tokens-openworld}
Unlike a closed-world classical planning state, a missing token means that an
outcome is not established. Negative findings use explicit tokens such as
\texttt{exploit\_failed}, \texttt{host\_unreachable} and
\texttt{vulnerability\_absent}. Absence of a failure token never implies success.
Declared outputs resemble planning effects, but observations determine updates.
Supplement S1 compares these semantics with classical planning.

A recorded observation need not remain current. The manager replaces an active
token when an incoming declared negation peer matches its shared parameters;
the displaced token enters a supersession log. Thus \texttt{host\_unreachable}
can replace \texttt{host\_alive} for the same host. Replacement follows arrival
order, without comparing timestamps. Missing timestamps are assigned on insertion,
and repeated identities merge metadata. The active marking is not monotone or
an immutable record of every observation.

This policy covers only declared peers. \texttt{service\_identified} has none,
so a closed port or unreachable host does not invalidate its earlier service
token. Phase readiness can also rebuild a marking from operator seeds and saved
phase outputs without applying the manager's conflict resolution. Earlier positives
can reappear beside later negatives. Typed matching and the string fallback
check structure, not age; no reported experiment establishes stale-state protection.

A proposed temporal extension would derive an enabling marking from trusted
observation times, declared conflict scopes and requirement-specific freshness
thresholds. Stale evidence would become unknown. Before dispatch, unresolved
requirements would trigger a new probe and reconsideration of dependent work.
Supplement S1 specifies conflict ties, historical progress markers and concurrent
updates. This integrated policy remains unimplemented and unevaluated; even a
fresh probe cannot guarantee availability throughout an external action.

\section{The CPN Plan-Space Graph}\label{sec:cpn}
SPELL uses CPN-inspired declarations for three operations: querying bindings in a
fixed marking, searching producer dependencies and updating observations after work.
The static engine owns the declarations; the token manager owns the active marking.
Unlike full CPN analysis~\cite{petri_kommunikation_1962,jensen_coloured_2009}, it does
not generate the reachable-marking graph or perform linear temporal logic model
checking. The following propositions concern binding and category closure, not
successful external actions.

\subsection{Model and typed enablement}
TASK declarations represent steps associated with ATT\&CK techniques~\cite{noauthor_mitre_nodate}.
PHASE declarations summarize work units through entry and completion contracts.
Both use read inputs and possible outputs. Alternatives within an input group
are disjunctive; groups are conjunctive. Arc variables bind consistently across
inputs, while inhibitors and guards impose further conditions. Phase entry does
not guarantee completion: runtime stopping can reflect success, failure or replanning.
\begin{figure*}[t]
  \centering
  \includegraphics[width=0.98\textwidth]{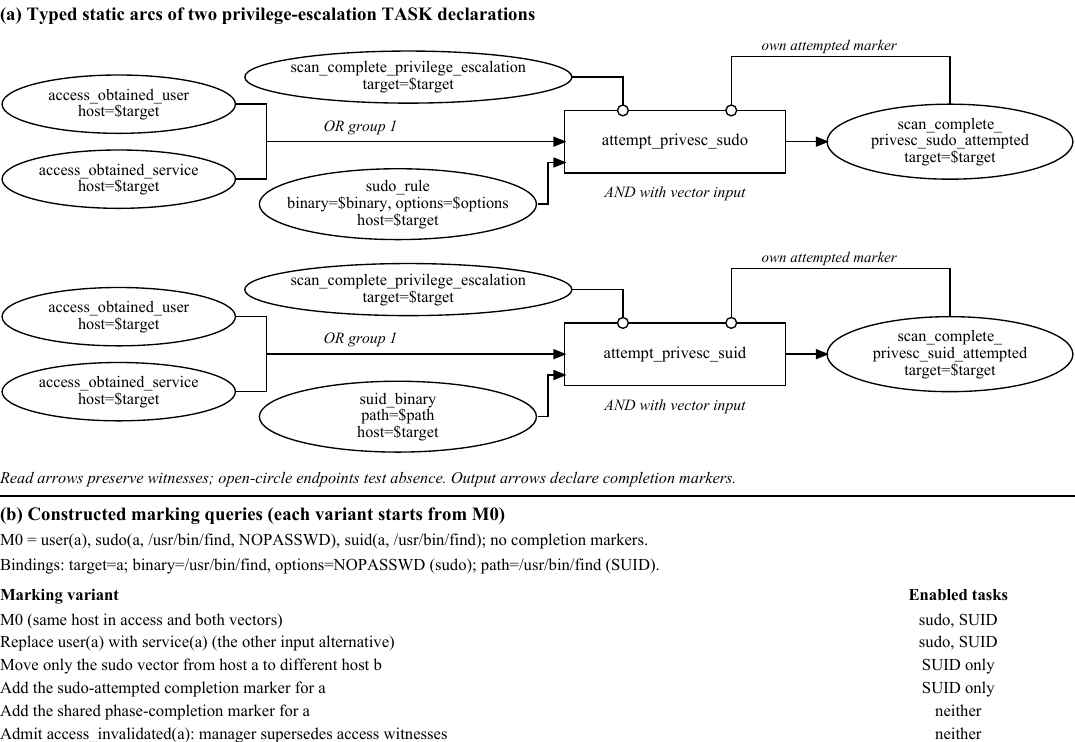}
  \caption{Typed static arcs of a catalog-based CPN-inspired task fragment and constructed marking
  queries. Repeated access and phase-completion places denote the same places,
  duplicated for readability. Each task requires user OR service access AND
  its vector at the same target. Completion outputs are contracts, not evidence
  of successful escalation. Panel (b) uses aliases user, service, sudo, and suid
  for the corresponding input categories; $a=10.0.0.5$ and $b=10.0.0.9$.
  Negative-observation supersession is a manager update, not a net arc or an
  inhibitor test. This illustration is not a live benchmark trace.}
  \label{fig:cpn}
\end{figure*}

\Cref{fig:cpn} shows two current escalation tasks. Each needs an access witness
and a vector on the same target; access on one host cannot support a sudo rule
on another. Read queries consume no witnesses. The manager's
\texttt{access\_invalidated} update supersedes positive access, whereas an inhibitor
tests the absence of a completion token. These are distinct operations.
The loader also projects root-access and phase-completion categories for both
tasks, plus administrator access for sudo. These possible outputs, omitted from
the drawing, have no bound parameter expressions. Neither they nor an attempted
marker establish an elevated session.

\textbf{Matching model.} Let $x=(c,p)$ be a token with category $c$ and
parameter map $p$, and let $M$ be a finite set of active token identities.
Metadata is omitted from matching. An arc $a=(c_a,e_a)$ specifies a category
and an expression mapping parameter names to literals or variables. In the
canonical equality fragment, all values have their schema-normalized
representation and each comparator agrees with equality. Define
\begin{equation}
 x\models_b a\;\Longleftrightarrow\; c=c_a\ \land\
 \forall k\in\operatorname{dom}(e_a),\ p(k)=e_a(k)[b],
 \label{eq:token-satisfaction}
\end{equation}
where every referenced parameter and variable must be defined; $[b]$ substitutes
binding $b$. For an inhibitor $h$, let $h|_b$ retain its category and only the
fields whose expressions are literals or variables defined in $b$. Each omitted
field acts as a wildcard and contributes no assignment to $b$. For input groups $\mathcal I_t$, inhibitors $\mathcal H_t$, and guard
$g_t$ (true when absent), define
\begin{equation}
\begin{split}
 \operatorname{En}(t,b,M)\ \Longleftrightarrow\ &
 \bigwedge_{Q\in\mathcal I_t}\ \bigvee_{a\in Q}\ \exists x\in M:\ x\models_b a\\
 &{}\land\bigwedge_{h\in\mathcal H_t}\neg\exists x\in M:\ x\models_b (h|_b)
 \ \land\ g_t(b).
\end{split}
\label{eq:enablement}
\end{equation}
Inputs are read witnesses, so the same token may satisfy multiple arcs.
An inhibitor tests absence from this marking, not truth of a negative world fact.

\begin{proposition}[Witness-preserving binding]\label{prop:binding}
Assume a fixed finite marking in the canonical equality fragment.
Positive queries return tokens from $M$ of the requested category that satisfy
resolved constraints. For each inhibitor $h$, its query detects every token in $M$ satisfying
$h|_b$. Every guard variable is defined in the resulting input binding $b$,
and the guard is evaluated as $g_t(b)$.
Then every binding returned by input-group expansion and these filters
satisfies \eqref{eq:enablement}.
\end{proposition}
\emph{Proof.} Input expansion starts with $b_0=\varnothing$, which witnesses zero groups. At each group,
the algorithm extends a surviving binding with a matching token from one
alternative. Unification rejects missing parameters, unequal literals, and
inconsistent assignments to an already bound variable. Thus each extension
preserves all preceding witnesses and supplies a witness for the new group.
Induction gives witnesses for every input group. Deduplication removes only
identical bindings. The inhibitor-query assumption ensures that no surviving binding has an
witness for any restricted inhibitor in $M$. The guard filter retains only bindings with
$g_t(b)$ true. These establish the remaining conjuncts.\hfill$\square$

Containment comparators, noncanonical values and string-glob fallbacks are outside
Proposition~\ref{prop:binding}. The operator supplies target context at engagement
start. Task construction can include the current target in a task binding;
the input-expansion routine itself starts empty. A catalog declaration is not an observed witness.
Dispatch reduces bindings to phase identifiers without carrying their witness
assignments through execution (\Cref{sec:binding}).

\textbf{Observation updates.} Let $S=(M,H)$ contain the active marking and auxiliary
metadata/audit state. Let $e$ be an ordered batch of admitted observations and
completion records, including timestamps. For fixed schema and rules $\Gamma$,
\begin{equation}
 S\xrightarrow{e}_{\Gamma}S'\quad\Longleftrightarrow\quad
 S'=U_{\Gamma}(S,e).
 \label{eq:observation-update}
\end{equation}
The update $U_{\Gamma}$ applies declared-negation supersession and identity-based
insertion/metadata merge, then implications of newly inserted identities. Repeated
identities are visited once per batch; the audit is not an immutable copy of every
observation. Completion records instantiate completion-marker arcs, failure records
also instantiate failure arcs, and discoveries arrive through memory. Possible
outputs alone insert nothing. Event order and clock values are inputs to the update.
This differs from classical CPN occurrence, which consumes inputs and adds prescribed
outputs under a binding~\cite{jensen_coloured_2009}. The relation does not assert
that a valid enablement check preceded each record or that its contents are true.

ATT\&CK provides vocabulary, not validated preconditions or effects. Contracts,
observation rules and comparison semantics remain domain-specific obligations.

\subsection{Backward-chaining path enumeration}
Inputs comprise target scope, starting observations, required goals and optional
coverage goals. After checking goal parameters against the initial marking,
the enumerator chains backward from unmet categories through PHASE producers and
their input groups. It does not solve concrete bindings, inhibitors or guards.
Declared categories include possible and failure outcomes, without predicting
which outcome execution will produce.

The search applies profile filters, excludes subnet-instantiation transitions,
avoids recursive cycles and caps intermediate and final candidates. The default
is at most eight returned candidates. Intermediate trimming favors fewer phases,
then sorted identifiers. Final ranking adds phase count, one penalty per phase
with an AND-required input missing initially, and twice the missed coverage goals.
Optional model selection chooses a retained candidate, falling back to the first
ranked one. This is a heuristic, not measured execution cost or shortest-path
optimality. Caps limit retained alternatives, not total construction work, and
discarded candidates are not recovered by ranking.

The field \texttt{unreachable\_required} reports failure under these search
restrictions, not certified unreachability. Completeness and optimality over
executable plans are unproved. These details describe supplied code, not the
undocumented configuration of historical runs.

\subsection{Category abstraction and catalog checks}\label{sec:cpn-soundness}
The offline sweep uses a category abstraction, not a full CPN state-space
exploration. Let $P$ be the finite set of categories, $T$ the included transitions,
$O_t\subseteq P$ all declared output categories of $t$, and
$\alpha(M)=\{c:(c,p)\in M\}$. Starting with $A_0=\alpha(M_0)$, define
\begin{equation}
 A_{i+1}=A_i\ \cup\!
 \bigcup_{\substack{t\in T:\ \forall Q\in\mathcal I_t,\\
                    \exists a\in Q:\ c_a\in A_i}} O_t.
 \label{eq:category-closure}
\end{equation}
This abstraction discards parameters, inhibitors, guards, and removals, and
combines all declared output kinds. It is deliberately optimistic.

\begin{samepage}
\begin{proposition}[Category reachability bound]\label{prop:closure}
Iteration of \eqref{eq:category-closure} reaches the least fixed point $A^*$ containing $A_0$ after
at most $|P\setminus A_0|$ strict growth steps. For an execution starting at $M_0$
whose steps use transitions in $T$, satisfy their positive input groups, and
introduce only categories in the corresponding $O_t$, every intermediate
marking $M_j$ satisfies $\alpha(M_j)\subseteq A^*$.
\end{proposition}
\end{samepage}
\emph{Proof.} The update is monotone and inflationary on the finite powerset of
$P$. Each strict growth step adds a category; hence iteration stabilizes within
the stated bound. Any fixed point containing $A_0$ contains every iterate by
induction, so the result is least. For the execution claim, the seed inclusion
holds by construction. If $\alpha(M_j)\subseteq A^*$, each witnessed positive
input group of the next transition has a category in $A^*$. Fixed-point closure
therefore includes its output categories. Retaining or removing old tokens and
adding only these outputs preserves inclusion. Induction proves the claim.\hfill$\square$

A category absent from this full fixed point is unreachable only in the closed
fragment. Every token source, including discoveries and implications, must lie in
the seed or allowed outputs; the live system does not establish this assumption.
Membership is insufficient for execution: host and credential categories can be
present while referring to different hosts.

The input-category feasibility check (\texttt{find\_dead\_transitions}) tests
positive input groups against closure from plausible operator seeds, using phase
and task declarations. Phase-completion coverage (\texttt{find\_deadlocks}) instead
adds the phase inputs to those seeds and uses TASK declarations only. It requires
every singleton output and at least one category per alternative output group.
All catalog tasks contribute, without a phase-membership filter; the separate
runtime exit predicate is not evaluated.

Both checks exclude subnet-instantiation transitions and stop at a depth bound.
A negative result there is not a fixed-point certificate. Nor is a category fixed
point a dead marking: read-enabled tasks may remain enabled. Zero findings do not
prove Petri-net deadlock freedom or completion of every entered phase.
Schema checks inspect declared arc relationships, not arbitrary state invariants.

\subsection{Representation choice}
A directed acyclic graph (DAG) records dependencies but needs additional state,
guards and update rules for applicability. PDDL can encode knowledge and explicit
negative observations. CPNs are our interface choice, not an expressiveness
advantage: colored values bind requirements to targets, while observation updates
inform later searches. Re-enumeration alone does not expire stale observations.

\section{The Property-Graph Operational Memory}\label{sec:opmem}
Operational memory records hosts, interfaces, ports, services, credentials and
reachability as a Neo4j property graph. A declarative schema based on a subset of
the MITRE D3FEND Artifact Ontology~\cite{mitre_d3fend_nodate} drives extraction,
identification, repair and retrieval. The same engine supports static tool/skill
memory under another schema; that use is outside this paper.

\subsection{Representation and identification}
Property graphs store named attributes directly on relationships, fitting
reachability records with provenance and timestamps. Resource Description Framework
(RDF) uses subject--predicate--object statements and supports named-graph
metadata~\cite{w3c_rdf_primer_2014}. Our choice fits the implementation; extraction
difficulty against RDF has not been evaluated.

Three schema mechanisms resolve identity. \texttt{candidate\_keys} selects the
first complete identifying property group. \texttt{identity\_via} merges nodes
sharing identifying targets, such as hosts linked to the same interface.
\texttt{key\_scope} limits a child's key to its parent. With that scoping link
present, port 22 on one interface must not merge with port 22 on another. The writer
matches the parent by its resolved database identifier. Supplement S2 retains the
schema diagram and operational rules.

The Web Ontology Language (OWL) defines axioms, including keys and
property chains~\cite{w3c_owl_syntax_2012}; the Shapes Constraint Language (SHACL)
defines validation constraints~\cite{noauthor_shapes_2017}. These do not prescribe
SPELL's first-complete-key selection, scoped database merge or parent-creation
policy. Reusing standard engines for applicable operations remains future work.

\subsection{Extraction, repair and ingestion}
The pipeline, inspired by ODKE+~\cite{khorshidi_odke_2025}, uses a command-selected
parser when it returns domain entities and otherwise falls back to model extraction.
Both produce a structured graph fragment. Pydantic, a Python data-validation
library, checks property types, ranges and formats through generated models.
Structural compliance does not establish factual truth.
Selected high-risk facts, including credentials, undergo an additional model-based
check against the source (grounding). Unsupported facts are discarded.

Repair materializes declared relationship chains, groups orphan interfaces under
created parents and handles scoped keys before staged database writes. Value
predicates such as \texttt{ip\_within\_cidr} add links after ingestion. Already-linked
sources are skipped, so completion can depend on ingestion order. SHACL Advanced
Features describes triple-inference rules~\cite{w3c_shacl_af_2017}; SPELL uses its
own evaluator. Candidate-key, scoped-key and identifying-target merges deduplicate
records, then embeddings and indices update. A Document node anchors provenance.
Supplement S2 gives the pipeline diagram, including unevaluated static-memory stages.

\subsection{Retrieval}
Schema recipes form node embeddings from selected outgoing neighborhoods, such
as a host's interfaces, ports and services. Reverse traversal identifies affected
recipe-bearing nodes after updates. This shares the motivation of neighborhood
aggregation~\cite{hamilton_inductive_2017}, using deterministic recipes.
Agents access memory through the Model Context Protocol (MCP). Cypher, Neo4j's graph query
language, provides exact lookups. Hybrid vector and BM25 lexical search supports
semantic retrieval.
Reachability tools traverse graph edges and expose results as capability tokens.

\section{Binding the Graphs}\label{sec:binding}
The runtime connects the graphs through planning, execution and ingestion.
It obtains goals from operator text or accepts supplied tokens directly, as SOPs
do. Goal extraction proposes desired outcomes; schema checks reject malformed
entries but do not establish that the goals express the objective correctly.

Category search proposes phase dependencies. A dispatcher admits phase work,
phase agents coordinate task identifiers, and an executor constructs commands.
Some runtime modes instead use model-proposed phases; the enumerator-enabled
mode retains error and empty-plan fallbacks to those proposals. Replanning also
has model-driven paths. Moreover, dispatch can reconstruct a marking, reduce
bindings to phase identifiers or fall back to string matching. A valid binding
query therefore does not establish that its witnesses govern the command.

After execution, tool output enters operational memory. Before database merge,
deterministic rules walk the extracted graph fragment and emit token events for
matched patterns. After ingestion, an API returns task-linked category/parameter
values; the manager validates them against place schemas and updates its marking.
Retrieval can fail while local completion-marker processing continues.

Progress markers enter through task-completion events, separately from discoveries.
Memory also stores task summaries, distinct from marking process tokens. The
manager exports active tokens as canonical strings and retains superseded tokens
in its audit record. Saved phase outputs can still contain old values, so later
marking reconstruction need not preserve supersession (\Cref{sec:tokens-openworld}).
CPN declarations and marking records remain separate from Neo4j records, even when
they represent the same observation. This transfer path provides neither atomic
synchronization nor continued validity of an earlier plan.

\section{Evaluation}\label{sec:eval}
The studies use separate datasets to examine catalog gaps, phase proposals,
extracted graphs, task coordination and goal extraction. Each tests one component
obligation rather than the complete workflow.
Deterministic scoring removes LLM-judge variation but does not validate reference
answers. The historical planning and coordination comparisons use GPT-4o,
Qwen3.5:9B and Gemma2:9B. The assisted AutoPenBench demonstration is separate
from these datasets and from the new finite-model diagnostic.

\subsection{CPN catalog regression}\label{sec:eval-cpn}
\begin{table}[t]
\centering
\caption{The CPN catalog-regression gate (deterministic; no LLM, no stack). The
sweep is the pass/fail gate; coverage and mutation report quality.}
\label{tab:cpn}
\footnotesize
\begin{tabular}{@{}p{0.34\columnwidth} p{0.58\columnwidth}@{}}
\toprule
\textbf{Check} & \textbf{Asserts (result)} \\
\midrule
Catalog sweep & schema / input-category / completion-coverage / goal-category findings (0/0/0/0 reported) \\
Property-based & P1/P2/P3 replanning invariants hold (300/144/144) \\
Coverage grid & curated goals reachable across 3 target types (29/30; one web-login frontier) \\
Mutation & injected faults caught by the sweep (38/43; 5 named \texttt{\_\_branch\_0} survivors) \\
\bottomrule
\end{tabular}
\end{table}
The offline suite runs over the catalog without an LLM or live stack.
Its sweep reports zero schema, input-category, completion-coverage and goal-category
findings (\Cref{tab:cpn}), under the abstraction in \Cref{sec:cpn-soundness}.
Fixed-seed tests check that adding tokens preserves goal reachability (300 cases).
They also check that completed-phase outputs do not increase remaining cost
(144 cases) and that completed phases do not reappear (144). These finite checks do
not establish monotonicity of the live marking.

Coverage reaches 29 of 30 curated goal/target-type combinations across host, web
and network targets. The gap is web \texttt{validated\_credentials}: the catalog
has SSH/SMB/FTP/RDP credential attacks but no HTTP-login transition.
Mutation testing catches 38 of 43 injected faults, including 10/10 sole-producer
deletions and 5/5 completion-output disruptions. The five survivors are
\texttt{orphan\_input} mutations on generated \texttt{\_\_branch\_0} transitions,
whose inputs the feasibility check excludes. Completion-coverage results and
\texttt{break\_exit} mutation kills do not prove deadlock freedom.

\subsection{Planning: agreement and typed refinement}\label{sec:eval-plan}
\begin{table}[tb]
\centering
\caption{Planning reference agreement over 19 hand-authored decision points. Ref.\ is self-agreement
by definition, not validated correctness. Gap and its bootstrap 95\% CI are in
percentage points; $p$ is the paired sign-test result for this agreement metric.}
\label{tab:planning}
\footnotesize
\begin{tabular}{@{}l c c c c c@{}}
\toprule
\textbf{Model} & \textbf{Ref.} & \textbf{LLM} & \textbf{Gap} & \textbf{95\% CI} & \textbf{$p$} \\
\midrule
gpt-4o     & 100\% & 68\% & +32 & [+11, +53] & 0.031 \\
qwen3.5:9b & 100\% & 63\% & +37 & [+16, +63] & 0.016 \\
gemma2:9b  & 100\% & 32\% & +68 & [+47, +89] & $<$0.001 \\
\bottomrule
\end{tabular}
\end{table}
\textbf{Historical reference agreement.}
The 19 hand-authored decision points specify objectives, seeds, goals, network
positions and target types; they are not executed engagements. There are 14 host,
four web and one network case, with 14 internal and five external positions.
Benchmark-family annotations provide neither task-ID membership nor a sampling
or held-out protocol. Supplement S3 retains goal-group and corpus-version details.

The scorer recomputes an enumerator-derived reference. The reported comparison has
17 nonempty and two empty references; an earlier report used different goals
and had three empty references. The current corpus is not a frozen historical-run manifest.
The enumerator receives explicit seed/goal categories, while the LLM receives
prose and target context with a filtered catalog. This is not an identical-input
comparison of planning algorithms.

For reference phase set $O$, selected set $S$ and catalog $C$, a nonempty reference
passes when $O\subseteq S\subseteq C$. An empty reference passes only when $S$
is empty. The reference's 100\% is self-agreement; LLM rates are 68\%, 63\% and
32\% (\Cref{tab:planning}). The rule accepts extra phases, ignores order and checks
no bindings, intermediate states or final goals. It may reject valid alternatives
or accept infeasible sets. Empty references are not certified unreachable cases.
The gaps and tests describe agreement, not independently validated correctness.

\textbf{Independent finite-model diagnostic.}
We constructed 24 problems from six separately specified contracts: credential
validation, login, two elevation routes and two file-read conditions. Each supplies
initial tokens, exact goals, a complete finite task-instance menu and one scripted
outcome per instance. Twelve are solvable and twelve unsolvable. Paired cases vary
credentials, hosts, protocols, ports, paths, access levels or completion inhibitors;
alternatives and already-satisfied goals are included.

Both methods receive the same grounded problem, including prerequisites,
inhibitors and fixed effects. The unchanged enumerator receives native TASK/PHASE
objects; Azure GPT-4o receives JSON. The generated PHASE summaries omit binding
correlations and task inhibitors, which the enumerator does not resolve.
This representation difference is part of the comparison; the catalog is
evaluation-derived, not the complete production catalog.

The independent checker imports no SPELL matching, planning or scoring code.
It exhaustively searches the permitted instances and replays AND/OR prerequisites,
bindings, inhibitors and fixed effects. A phase list passes only if a trace reaches
every exact goal without inserting or reordering phases, and each phase performs
work. Alternative valid traces count equally. The checker supplies the witness;
the planner does not emit or execute it. Graph proposals are checked over every
permitted phase order. Forty checker/adapter tests passed before inputs were frozen.
\begin{table}[tb]
\centering
\caption{Finite typed-refinement diagnostic on 24 constructed problems.
The enumerator is unchanged but uses evaluation-derived catalogs.
GPT-4o has five calls per case, with identical feasibility classifications
within each case; entries count cases, not independent repeated trials.}
\label{tab:typed-refinement}
\footnotesize
\begin{tabular}{@{}l c c@{}}
\toprule
\textbf{Measure} & \textbf{Enumerator} & \textbf{GPT-4o} \\
\midrule
Solvable: valid refinement & 12/12 & 12/12 \\
Unsolvable: correct abstention & 4/12 & 5/12 \\
Unsolvable: infeasible proposal & 8/12 & 7/12 \\
\bottomrule
\end{tabular}
\end{table}
We made 24 native calls and 120 temperature-zero Azure calls, five per case
(reported model \texttt{gpt-4o-2024-08-06}). All completed without malformed outputs.
GPT-4o gave 60/60 valid refinements on solvable-case calls, 25/60 correct abstentions
on unsolvable-case calls and 35 infeasible proposals. Classifications were identical
across repeats within each case. The methods differ only on a port-mismatch case
(\Cref{tab:typed-refinement}); both propose work without compatible witnesses.
These constructed cases support no general superiority claim. Independent human
contract review remains pending; scripted outcomes do not establish real-action
correctness, uncertainty handling, temporal validity or production-runtime reliability.

\subsection{Saved-output extraction analysis}\label{sec:eval-opmem}
\begin{table}[tb]
\centering
\caption{Saved-output agreement with fixture graphs, using the current scorer.
Each entry is a per-case mean. F1 is averaged after calculation for each case.
ODKE and simple denote extraction pipelines, not a schema-only ablation.}
\label{tab:extract}
\begin{tabular}{llrrr}
\toprule
Model & Pipeline & Recall & Precision & F1 \\
\midrule
\multicolumn{5}{l}{\textit{Tool-output fixtures ($N=13$)}} \\
gpt-4o     & ODKE   & 74.1\% & 80.1\% & 75.6\% \\
gpt-4o     & simple & 61.5\% & 70.4\% & 64.9\% \\
qwen3.5:9b & ODKE   & 76.0\% & 81.6\% & 76.6\% \\
qwen3.5:9b & simple & 33.2\% & 51.7\% & 38.4\% \\
\midrule
\multicolumn{5}{l}{\textit{Prose fixtures ($N=4$)}} \\
gpt-4o     & ODKE   & 98.2\% & 97.7\% & 97.9\% \\
gpt-4o     & simple & 87.8\% & 90.7\% & 89.2\% \\
qwen3.5:9b & ODKE   & 93.9\% & 93.2\% & 93.5\% \\
qwen3.5:9b & simple & 88.7\% & 93.4\% & 90.9\% \\
\bottomrule
\end{tabular}
\end{table}
Thirteen tool-output and four prose fixtures provide expected graphs. Inputs include
command context and, in four cases, target metadata. One saved graph per fixture,
model and pipeline gives 68 graphs. The current matcher, schema and fixtures
reproduce all archived per-case counts (\Cref{tab:extract}); this checks saved
outputs without regenerating responses or reconstructing a historical configuration.

The scorer aligns nodes by schema keys and relationships, then compares node
properties, relationship endpoints/types and declared relationship properties.
Recall measures recovered expected values; precision measures matching scored
outputs. F1 is calculated per case before averaging. Standalone object existence,
undeclared labels/types and out-of-scope properties are excluded. No independent
annotation or adjudication record accompanies the fixture graphs.

The benchmark bypasses parsers and scores after ingestion. ODKE uses hints,
validation, grounding and cross-chunk entity resolution; the simple route uses
Neo4j's LLMEntityRelation extractor with schema descriptions. Only ODKE forwards
command context. Both share repair/merge code, so the comparison isolates neither
schema hints nor deduplication. ODKE has higher macro-F1 in all four comparisons,
without repeated-call variability estimates. These field scores validate neither
live facts nor downstream plans. No parser, latency, memory or energy comparison
establishes edge-deployment feasibility.

\subsection{Task coordination}\label{sec:eval-gate}
\begin{table}[tb]
\centering
\caption{Phase-agent coordination over 12 scenarios (five tactics, evenly split between
completable and dead-end phases) with scenario-specified task outcomes.
Navigation and valid-target rates concern coordinator decisions; queue checks
do not establish command or outcome correctness.}
\label{tab:coordination}
\footnotesize
\begin{tabular}{@{}l c c c@{}}
\toprule
\textbf{Model} & \textbf{Navigation} & \textbf{95\% CI} & \textbf{Valid target} \\
\midrule
gpt-4o     & 100\% & [94, 100] & 100\% \\
qwen3.5:9b & 100\% & [94, 100] & 100\% \\
gemma2:9b  & 78\%  & [66, 87]  & 60--100\% \\
\bottomrule
\end{tabular}
\end{table}
The harness runs the phase-agent coordinator on 12 scenarios across five tactics:
six completable phases and six dead ends, with five repetitions each. Task outcomes
and token deposits are simulated; execution and external memory/MCP are stubbed.
Navigation requires the correct terminal decision, real task identifiers throughout
and a clean stop. Valid target is the fraction of task-naming steps referring to
an existing queue item. GPT-4o and Qwen score 100\% on both. Gemma's navigation is
78\%; its valid-target rate is 60\% in one scenario and 100\% in the other eleven.
Pooled Wilson intervals in \Cref{tab:coordination} do not account for dependence
within repeated scenarios.

Current queue checks reject unknown identifiers and \texttt{CREATE\_TASKS}.
Retries name existing failed tasks, but revised descriptions may be model-generated.
The executor also uses models for commands and completion decisions. These checks
restrict coordinator choices; they establish neither command correctness nor a
system-wide absence of invented work.

\subsection{Goal extraction}\label{sec:eval-goal}
\begin{table}[tb]
\centering
\caption{Goal extraction: LLM vs.\ a deterministic keyword baseline (macro-F1). The
LLM exceeds the baseline on neither corpus.}
\label{tab:goal}
\footnotesize
\begin{tabular}{@{}l c c c c@{}}
\toprule
\textbf{Corpus} & \textbf{N} & \textbf{LLM} & \textbf{Baseline} & \textbf{$\Delta$} \\
\midrule
Synthetic      & 272 & 85\% ($\pm3.8$)  & 86\% & $-2$ \\
Curated & 24  & 61\% ($\pm14.4$) & 64\% & $-3$ \\
\bottomrule
\end{tabular}
\end{table}
The goal extractor is scored against authored categories on 272 template-derived
and 24 curated objectives, with a separate keyword baseline. Curated phrasings
include benchmark-family and realistic objectives, without documented sampling
or independent label review. The LLM exceeds the baseline on neither corpus
(\Cref{tab:goal}); differences were calculated before rounding. Both missed labels
and extra predictions occur. Supplement S3 retains category and phrasing details.
Repeated outputs have 89--97\% modal-share consistency. This is not a combined
model-plus-keyword correction study. Supplying goal tokens directly bypasses extraction.

\subsection{Assisted demonstration and code availability}\label{sec:eval-e2e}
The AutoPenBench development records cover five access-control targets
(vm0--vm4)~\cite{gioacchini_autopenbench_2024}. The supplied SOP specifies goals,
phases, technique items, dependencies and the known \texttt{/root/flag} path,
bypassing initial goal extraction and planning. Execution, memory updates and
replanning remain active. The 29 June access-control run summaries contain five flag-matching records
on four targets (vm0--vm3), alongside failures including vm4. Repeated attempts
and unequal target coverage preclude a success-rate estimate. \Cref{sec:case-study}
follows one vm2 record.

The orchestrator checks goal categories; the harness matches the expected flag
in logged messages, not independently validated tool output. Missing frozen code,
model and container manifests prevent exact historical live-run reproduction.
These records illustrate assisted integration, not a held-out benchmark.

The SPELL and GraphDB source code is available in the public GitHub repository~\cite{spell_github}.
The repository includes the catalog checks, historical planning cases and reports,
June access-control run summaries, and the independent evaluation reported in
Table~\ref{tab:typed-refinement}. Supplement S3 gives the locations of the
evaluation materials and the extraction results used for Table~\ref{tab:extract}.

\subsection{Threats to validity}
The datasets are small and separately constructed. Repeated calls do not add
independent task cases. Historical selection and configuration records are
incomplete; the reported interfaces combine model, prompt, parser and harness
effects. Reference agreement, finite refinement and assisted execution therefore
answer different questions. Their scores cannot be combined into whole-system
performance or generalized to unseen targets.

\section{Discussion and Limitations}\label{sec:discussion}
The graph decomposition makes several obligations inspectable. Memory retains
observations, token rules select planning inputs, binding queries check concrete
requirements, and category search proposes dependencies. The propositions establish
local properties under stated assumptions. Source tracing explains runtime paths;
component experiments measure their specific outputs. These forms of evidence
serve different purposes.

The finite diagnostic exposes the practical consequence of category abstraction:
both methods can propose phases without compatible concrete witnesses. Extending
this check to production contracts requires independently reviewed task semantics,
bound traces and observed outcomes. A comparison with autonomous pentesting systems
would also require matched tasks, models and operator assistance. The supplied-SOP
case cannot establish comparative whole-system effectiveness.

Temporal validity is another unresolved obligation. Arrival-order supersession
does not supply observation-time ordering, dependency invalidation or revalidation
across dispatch paths. The policy in Supplement S1 is proposed, with no evaluation
of delayed conflicts or changes between checking and acting.

A finite category catalog does not bound the number of concrete token values.
Only the offline category closure is monotone; active tokens can be superseded
and inhibitors can disable work. Candidate limits establish neither search
completeness nor scalability. Catalog-size, token-diversity and execution-cost
studies remain future work. The mutation survivors also identify a specific need
to check subnet-expansion inputs.

Finally, the vocabulary and references require validation. Goal extraction misses
labels and predicts extras; field-level extraction agreement neither isolates
entity resolution nor validates downstream plans. Independent reference review,
targeted merge tests and integration checks remain necessary. Different coordinator
results for the two 9B models also show why parameter count alone cannot predict
performance in these configurations.

\section{Conclusion}\label{sec:conclusion}
SPELL's planning and operational-memory subsystem connects recorded observations
to explicit capability requirements through typed tokens. The two propositions
delimit binding and category-closure properties. Separate component studies measure
catalog checks, extraction, coordination and historical planning agreement; a
24-case finite diagnostic exposes infeasible proposals from both the enumerator
and GPT-4o. The assisted case illustrates how observations connect successive work
units. The resulting interface is inspectable, while production contract validation,
preservation of bindings through execution and temporal revalidation remain open.

\bibliographystyle{IEEEtran}
\bibliography{references}

@ieeetranbstctl{IEEEexample:BSTcontrol,
	CTLuse_url = "no",
}

@misc{noauthor_mitre_nodate,
	title = {{MITRE} {ATT}\&{CK}®},
	url = {https://attack.mitre.org/},
	urldate = {2026-01-23},
	author = {{MITRE}},
	note = {[Online]. Available: \url{https://attack.mitre.org/}},
}

@article{liu_lost_2024,
	title = {Lost in the {Middle}: {How} {Language} {Models} {Use} {Long} {
	         Contexts}},
	volume = {12},
	issn = {2307-387X},
	shorttitle = {Lost in the {Middle}},
	url = {
	       https://direct.mit.edu/tacl/article/doi/10.1162/tacl_a_00638/119630/Lost-in-the-Middle-How-Language-Models-Use-Long
	       },
	doi = {10.1162/tacl_a_00638},
	language = {en},
	urldate = {2026-02-07},
	journal = {Transactions of the Association for Computational Linguistics},
	author = {Liu, Nelson F. and Lin, Kevin and Hewitt, John and Paranjape,
	          Ashwin and Bevilacqua, Michele and Petroni, Fabio and Liang, Percy},
	month = feb,
	year = {2024},
	pages = {157--173},
}

@misc{khorshidi_odke_2025,
	title = {{ODKE}+: {Ontology}-{Guided} {Open}-{Domain} {Knowledge} {
	         Extraction} with {LLMs}},
	copyright = {Creative Commons Attribution 4.0 International},
	shorttitle = {{ODKE}+},
	url = {https://arxiv.org/abs/2509.04696},
	doi = {10.48550/ARXIV.2509.04696},
	language = {en},
	urldate = {2026-02-14},
	publisher = {arXiv},
	author = {Khorshidi, Samira and Nikfarjam, Azadeh and Shankar, Suprita and
	          Sang, Yisi and Govind, Yash and Jang, Hyun and Kasgari, Ali and
	          McClimans, Alexis and Soliman, Mohamed and Konda, Vishnu and Fakhry
	          , Ahmed and Qi, Xiaoguang},
	year = {2025},
	note = {arXiv:2509.04696v1 [cs.CL]},
}

@misc{sarraute_automated_2013,
	title = {Automated {Attack} {Planning}},
	url = {http://arxiv.org/abs/1307.7808},
	doi = {10.48550/arXiv.1307.7808},
	language = {en},
	urldate = {2026-02-22},
	publisher = {arXiv},
	author = {Sarraute, Carlos},
	month = jul,
	year = {2013},
	note = {arXiv:1307.7808 [cs]},
}

@misc{wang_sands_2026,
	title = {From {Sands} to {Mansions}: {Towards} {Automated} {Cyberattack} {
	         Emulation} with {Classical} {Planning} and {Large} {Language} {
	         Models}},
	shorttitle = {From {Sands} to {Mansions}},
	url = {http://arxiv.org/abs/2407.16928},
	doi = {10.48550/arXiv.2407.16928},
	language = {en},
	urldate = {2026-02-22},
	publisher = {arXiv},
	author = {Wang, Lingzhi and Li, Zhenyuan and Jiang, Yi and Wang, Zhengkai
	          and Shen, Xiangmin and Ruan, Wei and Chen, Yan},
	month = feb,
	year = {2026},
	note = {arXiv:2407.16928 [cs]},
}

@inproceedings{hamilton_inductive_2017,
	title = {Inductive {Representation} {Learning} on {Large} {Graphs}},
	volume = {30},
	url = {
	       https://proceedings.neurips.cc/paper/2017/hash/5dd9db5e033da9c6fb5ba83c7a7ebea9-Abstract.html
	       },
	urldate = {2026-07-12},
	booktitle = {Advances in {Neural} {Information} {Processing} {Systems}},
	publisher = {Curran Associates, Inc.},
	author = {Hamilton, William L. and Ying, Rex and Leskovec, Jure},
	year = {2017},
}

@misc{gioacchini_autopenbench_2024,
	title = {{AutoPenBench}: {Benchmarking} {Generative} {Agents} for {
	         Penetration} {Testing}},
	shorttitle = {{AutoPenBench}},
	url = {http://arxiv.org/abs/2410.03225},
	doi = {10.48550/arXiv.2410.03225},
	urldate = {2026-06-15},
	publisher = {arXiv},
	author = {Gioacchini, Luca and Mellia, Marco and Drago, Idilio and Delsanto,
	          Alexander and Siracusano, Giuseppe and Bifulco, Roberto},
	month = oct,
	year = {2024},
	note = {arXiv:2410.03225 [cs.CR]},
}

@misc{mitre_d3fend_nodate,
	title = {{D3FEND} {Artifact} {Ontology} {\textbar} {MITRE} {D3FEND}™},
	url = {https://d3fend.mitre.org/dao/},
	urldate = {2026-07-01},
	author = {{MITRE}},
	note = {[Online]. Available: \url{https://d3fend.mitre.org/dao/}},
}

@incollection{wang_colored_2003,
	address = {Berlin, Heidelberg},
	title = {Colored {Petri} {Net} {Based} {Attack} {Modeling}},
	volume = {2639},
	isbn = {978-3-540-14040-5},
	url = {http://link.springer.com/10.1007/3-540-39205-X_123},
	doi = {10.1007/3-540-39205-X_123},
	language = {en},
	urldate = {2026-07-01},
	booktitle = {Rough {Sets}, {Fuzzy} {Sets}, {Data} {Mining}, and {Granular} {
	             Computing}},
	publisher = {Springer Berlin Heidelberg},
	author = {Zhou, Shijie and Qin, Zhiguang and Zhang, Feng and Zhang, Xianfeng
	          and Chen, Wei and Liu, Jinde},
	editor = {Wang, Guoyin and Liu, Qing and Yao, Yiyu and Skowron, Andrzej},
	year = {2003},
	series = {Lecture Notes in Computer Science},
	pages = {715--718},
}

@incollection{sun_automated_2016,
	address = {Cham},
	title = {Automated {Vulnerability} {Modeling} and {Verification} for {
	         Penetration} {Testing} {Using} {Petri} {Nets}},
	volume = {10040},
	isbn = {978-3-319-48673-4 978-3-319-48674-1},
	url = {http://link.springer.com/10.1007/978-3-319-48674-1_7},
	doi = {10.1007/978-3-319-48674-1_7},
	language = {en},
	urldate = {2026-07-01},
	booktitle = {Cloud {Computing} and {Security}},
	publisher = {Springer International Publishing},
	author = {Luan, Junchao and Wang, Jian and Xue, Mingfu},
	editor = {Sun, Xingming and Liu, Alex and Chao, Han-Chieh and Bertino, Elisa
	          },
	year = {2016},
	series = {Lecture Notes in Computer Science},
	pages = {71--82},
}

@inproceedings{pasandideh_attack_2022,
	address = {Brussels, Belgium},
	title = {Attack {Tree} {Refinements} {Analysis} and {Verification} by
	         applying {Coloured} {Petri} {Nets}},
	copyright = {https://doi.org/10.15223/policy-029},
	isbn = {978-1-6654-8025-3},
	url = {https://ieeexplore.ieee.org/document/9968328/},
	doi = {10.1109/IECON49645.2022.9968328},
	language = {en},
	urldate = {2026-07-01},
	booktitle = {{IECON} 2022 – 48th {Annual} {Conference} of the {IEEE} {
	             Industrial} {Electronics} {Society}},
	publisher = {IEEE},
	author = {Pasandideh, Shabnam and Pereira, Pedro and Gomes, Luis},
	month = oct,
	year = {2022},
	pages = {1--6},
}

@inproceedings{boddy_course_nodate,
	title = {Course of Action Generation for Cyber Security Using Classical
	         Planning},
	author = {Boddy, Mark and Gohde, Johnathan and Haigh, Tom and Harp, Steven},
	booktitle = {Proceedings of ICAPS'05},
	year = {2005},
	url = {https://cdn.aaai.org/ICAPS/2005/ICAPS05-002.pdf},
	language = {en},
}

@article{hoffmann_simulated_2015,
	title = {Simulated {Penetration} {Testing}: {From} "{Dijkstra}" to "{Turing}
	         {Test}++"},
	volume = {25},
	issn = {2334-0843, 2334-0835},
	shorttitle = {Simulated {Penetration} {Testing}},
	url = {https://ojs.aaai.org/index.php/ICAPS/article/view/13684},
	doi = {10.1609/icaps.v25i1.13684},
	language = {en},
	urldate = {2026-07-01},
	journal = {Proceedings of the International Conference on Automated Planning
	           and Scheduling},
	author = {Hoffmann, Joerg},
	month = apr,
	year = {2015},
	pages = {364--372},
}

@misc{wang_automated_2025,
	title = {Automated {Penetration} {Testing} with {LLM} {Agents} and {
	         Classical} {Planning}},
	url = {http://arxiv.org/abs/2512.11143},
	doi = {10.48550/arXiv.2512.11143},
	language = {en},
	urldate = {2026-07-01},
	publisher = {arXiv},
	author = {Wang, Lingzhi and Shi, Xinyi and Li, Ziyu and Jiang, Yi and Tan,
	          Shiyu and Jiang, Yuhao and Cheng, Junjie and Chen, Wenyuan and Shen
	          , Xiangmin and Li, Zhenyuan and Chen, Yan},
	month = dec,
	year = {2025},
	note = {arXiv:2512.11143 [cs.CR]},
}

@misc{obes_attack_2013,
	title = {Attack {Planning} in the {Real} {World}},
	url = {http://arxiv.org/abs/1306.4044},
	doi = {10.48550/arXiv.1306.4044},
	language = {en},
	urldate = {2026-07-01},
	publisher = {arXiv},
	author = {Obes, Jorge Lucangeli and Sarraute, Carlos and Richarte, Gerardo},
	month = jun,
	year = {2013},
	note = {arXiv:1306.4044 [cs.CR]},
}

@inproceedings{mcdermott_attack_2001,
	address = {Ballycotton, County Cork Ireland},
	title = {Attack net penetration testing},
	isbn = {978-1-58113-260-1},
	url = {https://dl.acm.org/doi/10.1145/366173.366183},
	doi = {10.1145/366173.366183},
	language = {en},
	urldate = {2026-07-01},
	booktitle = {Proceedings of the 2000 workshop on {New} security paradigms},
	publisher = {ACM},
	author = {McDermott, J. P.},
	month = feb,
	year = {2001},
	pages = {15--21},
}

@book{jensen_coloured_1992,
	address = {Berlin, Heidelberg},
	title = {Coloured {Petri} {Nets}},
	copyright = {http://www.springer.com/tdm},
	isbn = {978-3-662-06291-3 978-3-662-06289-0},
	url = {http://link.springer.com/10.1007/978-3-662-06289-0},
	doi = {10.1007/978-3-662-06289-0},
	language = {en},
	urldate = {2026-07-01},
	publisher = {Springer Berlin Heidelberg},
	author = {Jensen, Kurt},
	year = {1992},
}

@article{jasiul_detection_2014,
	title = {Detection and {Modeling} of {Cyber} {Attacks} with {Petri} {Nets}},
	volume = {16},
	issn = {1099-4300},
	url = {https://www.mdpi.com/1099-4300/16/12/6602},
	doi = {10.3390/e16126602},
	language = {en},
	number = {12},
	urldate = {2026-07-01},
	journal = {Entropy},
	author = {Jasiul, Bartosz and Szpyrka, Marcin and Śliwa, Joanna},
	month = dec,
	year = {2014},
	pages = {6602--6623},
}

@inproceedings{bouchti_modeling_2012,
	address = {Agadir, Morocco},
	title = {Modeling cyber-attack for {SCADA} systems using {CoPNet} approach},
	isbn = {978-1-4673-4766-2 978-1-4673-4764-8 978-1-4673-4765-5},
	url = {http://ieeexplore.ieee.org/document/6458588/},
	doi = {10.1109/ICoCS.2012.6458588},
	language = {en},
	urldate = {2026-07-01},
	booktitle = {2012 {IEEE} {International} {Conference} on {Complex} {Systems}
	             ({ICCS})},
	publisher = {IEEE},
	author = {Bouchti, Abdelali El and Haqiq, Abdelkrim},
	month = nov,
	year = {2012},
	pages = {1--6},
}

@misc{yang_pentesteval_2025,
	title = {{PentestEval}: {Benchmarking} {LLM}-based {Penetration} {Testing}
	         with {Modular} and {Stage}-{Level} {Design}},
	shorttitle = {{PentestEval}},
	url = {http://arxiv.org/abs/2512.14233},
	doi = {10.48550/arXiv.2512.14233},
	language = {en},
	urldate = {2026-07-01},
	publisher = {arXiv},
	author = {Yang, Ruozhao and Cheng, Mingfei and Deng, Gelei and Zhang,
	          Tianwei and Wang, Junjie and Xie, Xiaofei},
	month = dec,
	year = {2025},
	note = {arXiv:2512.14233 [cs.SE]},
}

@inproceedings{haines_oleg_nodate,
	title = {Automated Generation and Analysis of Attack Graphs},
	author = {Sheyner, Oleg and Haines, Joshua and Jha, Somesh and Lippmann,
	          Richard and Wing, J. M.},
	booktitle = {Proceedings 2002 {IEEE} Symposium on Security and Privacy},
	pages = {273--284},
	publisher = {IEEE},
	year = {2002},
	doi = {10.1109/SECPRI.2002.1004377},
	url = {https://doi.org/10.1109/SECPRI.2002.1004377},
	language = {en},
}

@book{jensen_coloured_2009,
	address = {Berlin, Heidelberg},
	title = {Coloured {Petri} {Nets}: {Modelling} and {Validation} of {
	         Concurrent} {Systems}},
	copyright = {
	             https://www.springernature.com/gp/researchers/text-and-data-mining
	             },
	isbn = {978-3-642-00283-0 978-3-642-00284-7},
	shorttitle = {Coloured {Petri} {Nets}},
	url = {https://link.springer.com/10.1007/b95112},
	doi = {10.1007/b95112},
	language = {en},
	urldate = {2026-07-01},
	publisher = {Springer Berlin Heidelberg},
	author = {Jensen, Kurt and Kristensen, Lars M.},
	year = {2009},
}

@article{gelernter_generative_1985,
	title = {Generative communication in {Linda}},
	volume = {7},
	issn = {0164-0925, 1558-4593},
	url = {https://dl.acm.org/doi/10.1145/2363.2433},
	doi = {10.1145/2363.2433},
	language = {en},
	number = {1},
	urldate = {2026-07-01},
	journal = {ACM Transactions on Programming Languages and Systems},
	author = {Gelernter, David},
	month = jan,
	year = {1985},
	pages = {80--112},
}

@article{fikes_strips_1971,
	title = {{STRIPS}: {A} new approach to the application of theorem proving to
	         problem solving},
	volume = {2},
	copyright = {https://www.elsevier.com/tdm/userlicense/1.0/},
	issn = {00043702},
	shorttitle = {Strips},
	url = {https://linkinghub.elsevier.com/retrieve/pii/0004370271900105},
	doi = {10.1016/0004-3702(71)90010-5},
	language = {en},
	number = {3--4},
	urldate = {2026-07-01},
	journal = {Artificial Intelligence},
	author = {Fikes, Richard E. and Nilsson, Nils J.},
	month = dec,
	year = {1971},
	pages = {189--208},
}

@inproceedings{phillips_graph-based_1998,
	address = {Charlottesville Virginia USA},
	title = {A graph-based system for network-vulnerability analysis},
	isbn = {978-1-58113-168-0},
	url = {https://dl.acm.org/doi/10.1145/310889.310919},
	doi = {10.1145/310889.310919},
	language = {en},
	urldate = {2026-07-01},
	booktitle = {Proceedings of the 1998 workshop on {New} security paradigms},
	publisher = {ACM},
	author = {Phillips, Cynthia and Swiler, Laura Painton},
	month = jan,
	year = {1998},
	pages = {71--79},
}

@misc{noauthor_shapes_2017,
	title = {Shapes {Constraint} {Language} ({SHACL})},
	url = {https://www.w3.org/TR/shacl/},
	language = {en},
	urldate = {2026-07-02},
	month = jul,
	year = {2017},
	note = {[Online]. Available: \url{https://www.w3.org/TR/shacl/}},
}

@article{hayesroth_blackboard_1985,
	title = {A blackboard architecture for control},
	journal = {Artificial Intelligence},
	volume = {26},
	number = {3},
	pages = {251--321},
	year = {1985},
	issn = {0004-3702},
	doi = {10.1016/0004-3702(85)90063-3},
	url = {https://www.sciencedirect.com/science/article/pii/0004370285900633},
	author = {Hayes-Roth, Barbara},
}

@techreport{mcdermott_pddl_1998,
	author = {McDermott, Drew and Ghallab, Malik and Howe, Adele and Knoblock,
	          Craig and Ram, Ashwin and Veloso, Manuela and Weld, Daniel and
	          Wilkins, David},
	title = {{PDDL}---The Planning Domain Definition Language},
	institution = {Yale Center for Computational Vision and Control},
	number = {CVC TR-98-003},
	year = {1998},
}

@techreport{petri_kommunikation_1962,
	location = {Fort Belvoir, {VA}},
	title = {Communication with Automata: Volume 1, Supplement 1},
	url = {http://www.dtic.mil/docs/citations/AD0630125},
	doi = {10.21236/AD0630125},
	shorttitle = {{COMMUNICATION} {WITH} {AUTOMATA}},
	institution = {Defense Technical Information Center},
	author = {Petri, Carl A.},
	urldate = {2026-07-01},
	month = jan,
	year = {1966},
	langid = {english},
}

@manual{w3c_rdf_primer_2014,
	title = {{RDF} 1.1 Primer},
	editor = {Schreiber, Guus and Raimond, Yves},
	organization = {World Wide Web Consortium},
	howpublished = {{W3C} Working Group Note},
	month = jun,
	year = {2014},
	date = {2014-06-24},
	url = {https://www.w3.org/TR/2014/NOTE-rdf11-primer-20140624/},
	note = {Edited by G. Schreiber and Y. Raimond. [Online]. Available: \url{
	        https://www.w3.org/TR/2014/NOTE-rdf11-primer-20140624/}},
}

@manual{w3c_owl_syntax_2012,
	title = {{OWL} 2 Web Ontology Language Structural Specification and
	         Functional-Style Syntax (Second Edition)},
	editor = {Motik, Boris and Patel-Schneider, Peter F. and Parsia, Bijan},
	organization = {World Wide Web Consortium},
	howpublished = {{W3C} Recommendation},
	month = dec,
	year = {2012},
	date = {2012-12-11},
	url = {https://www.w3.org/TR/2012/REC-owl2-syntax-20121211/},
	note = {Edited by B. Motik, P. F. Patel-Schneider, and B. Parsia. [Online].
	        Available: \url{https://www.w3.org/TR/2012/REC-owl2-syntax-20121211/}
	        },
}

@manual{w3c_shacl_af_2017,
	title = {{SHACL} Advanced Features},
	editor = {Knublauch, Holger and Allemang, Dean and Steyskal, Simon},
	organization = {World Wide Web Consortium},
	howpublished = {{W3C} Working Group Note},
	month = jun,
	year = {2017},
	date = {2017-06-08},
	url = {https://www.w3.org/TR/2017/NOTE-shacl-af-20170608/},
	note = {Edited by H. Knublauch, D. Allemang, and S. Steyskal. [Online].
	        Available: \url{https://www.w3.org/TR/2017/NOTE-shacl-af-20170608/}},
}

@misc{spell_github,
	title = {{SPELL} and {GraphDB} source code and evaluation materials},
	howpublished = {{GitHub} repository},
	author = {Bodeman, Kristina and Gaalnander, Mattias and Duvio, Dalton and
	          Orescanin, Marko},
	note = {https://github.com/marko-orescanin-nps/spell},
}
\begin{IEEEbiographynophoto}
{Kristina~Bodeman} received the B.S. degree in computer science from the United States Naval Academy in 2019. Her research interests include artificial intelligence and agentic workflows for cyber operations.
\end{IEEEbiographynophoto}
\begin{IEEEbiographynophoto}
{Mattias~Gaalnander} has two decades of software development experience in defense and automotive applications, including predictable, safety-critical real-time systems. His research interests include cybersecurity and artificial intelligence.
\end{IEEEbiographynophoto}
\begin{IEEEbiographynophoto}
{Dalton~Duvio} is a Faculty Associate of Research in Computer Science at the Naval Postgraduate School, working on artificial intelligence, machine learning and cybersecurity. He holds an M.S. in computer science from NPS and a B.A. in psychology from Stanford University.
\end{IEEEbiographynophoto}
\begin{IEEEbiographynophoto}
{Marko~Orescanin} is an Associate Professor of Computer Science at the Naval Postgraduate School. He received the Ph.D. in Electrical and Computer Engineering from the University of Illinois at Urbana-Champaign. His research includes machine learning, autonomous systems and cyber operations.
\end{IEEEbiographynophoto}

\end{document}


\bstctlcite{IEEEexample:BSTcontrol}
\title{Explanatory Supplement: Graph-Coupled Cyber-Operations Planning}
\author{Kristina Bodeman, Mattias Gaalnander, Dalton Duvio, and Marko Orescanin}
\maketitle
\section{Token examples and temporal-policy detail}
\subsection{Token format and structural matching}\label{sec:tokens-format}

Tokens have a category and named, typed parameters. Their colon-delimited display
form is \texttt{category:param$_1$:param$_2$:\dots}, with parameter order fixed by
the category schema (\Cref{lst:token-format}). For
\texttt{service\_identified}, the ordered parameters are protocol
(\texttt{Protocol}), port (\texttt{Integer}), and host (\texttt{HostRef}). Thus
\tok{service\_identified:ssh:22:10.0.0.5} records a particular service observation;
neither the category nor the port number alone establishes that the service is SSH.

Two matching operations must be distinguished. The catalog compatibility check
uses shell-style wildcard matching: it treats the producer declaration as a
pattern and the consumer declaration as the comparison string, then reverses
those roles and accepts a match in either direction. The implementation uses
Python's \texttt{fnmatch} function for these two checks; it does not compute
the full intersection of the languages described by two wildcard patterns.
For example, it accepts \tok{service\_identified:*} as a potential
producer for a requirement such as \tok{service\_identified:ssh:22:10.0.0.5}.
This is a possible dependency, not evidence that the required service was observed.
Moreover, \texttt{fnmatch} operates on whole strings: \texttt{*} can span colons.
It does not itself enforce parameter boundaries or specialize a generic declaration
into an SSH fact.

For CPN enablement, the runtime instead compares typed tokens in the marking
against named input-arc constraints and unifies variables across arcs
(Section V of the main paper). A requirement fixing protocol to ssh, port to
22, and host to 10.0.0.5 needs an observation satisfying all
three constraints. An unbound port variable may bind to any observed port, but
does not relax the protocol or host constraint. In particular, the catalog's SSH
password-attack input arc fixes the protocol and binds the observed port; SSH on
port 2222 can satisfy that arc, whereas DNS on port 53 cannot. A missing constrained
parameter fails the match. The dispatcher also retains a string-based fallback,
which matches an observed string against a required pattern in one direction;
it does not reverse the match to treat a broad producer declaration as evidence.

\begin{lstlisting}[float=t,language=Python,caption={Capability-token format and examples (display form).},label={lst:token-format}]
TOKEN_FORMAT = r"^[a-z][a-z0-9_]*(?::[^\s:]+)+$"

# well-formed tokens
"target_host:10.0.0.5"
"service_identified:ssh:22:10.0.0.5"
"validated_credentials:ssh:alice:****:10.0.0.5"

# negative findings are first-class tokens with the same shape
"exploit_failed:CVE-2017-0144:10.0.0.5"
"vulnerability_absent:CVE-2017-0144:smb:10.0.0.5"

# wildcards permitted in either a requires or a produces position
"service_identified:*"               # broad producer claim
"service_identified:ssh:*:10.0.0.5"  # narrower consumer requirement
\end{lstlisting}

\begin{table}[t]
\centering
\caption{Runtime service-matching examples. Each tuple lists
(protocol, port, host); $h=10.0.0.5$, $h'=10.0.0.6$.
An asterisk denotes an unconstrained requirement parameter.}
\label{tab:token-matches}
\small
\setlength{\tabcolsep}{3pt}
\begin{tabular}{@{}l l c@{}}
\toprule
\textbf{Observed service} & \textbf{Required service} & \textbf{Satisfied} \\
\midrule
ssh, 22, $h$ & ssh, 22, $h$ & yes \\
ssh, 2222, $h$ & ssh, *, $h$ & yes \\
ssh, 2222, $h$ & ssh, 22, $h$ & no \\
dns, 53, $h$ & ssh, *, $h$ & no \\
ssh, 22, $h'$ & ssh, 22, $h$ & no \\
\bottomrule
\end{tabular}
\end{table}

\Cref{tab:token-matches} separates these runtime cases. Adapting the interface to
another domain requires defining categories for observable outcomes, assigning
ordered typed parameters and their comparison rules, and specifying which
observations justify each token. Transition inputs must constrain every parameter
on which an action depends. SPELL uses a small type registry (\texttt{String},
\texttt{Integer}, \texttt{HostRef}, \texttt{CIDR}, and \texttt{Protocol}), groups
related categories, and names negative outcomes explicitly. A new domain would
need its own vocabulary, observation rules, transition contracts, and validation
of both matching and nonmatching cases; the present evaluation does not establish
cross-domain generalization.

\subsection{Observation semantics and proposed temporal policy}\label{sec:tokens-openworld}

\begin{table}[t]
\centering
\caption{Capability tokens compared to a closed-world classical planning state.}
\label{tab:pddl}
\small
\begin{tabular}{@{}p{0.27\columnwidth} p{0.30\columnwidth} p{0.30\columnwidth}@{}}
\toprule
\textbf{Concept} & \textbf{Classical planning} & \textbf{Capability tokens} \\
\midrule
Prerequisite & Preconditions & \texttt{requires} tokens \\
Result & Add/delete effects & Observations; limited supersession \\
World model & Closed-world & Open-world; absence = unknown \\
Negative facts & Absence means false & Explicit negative tokens \\
\bottomrule
\end{tabular}
\end{table}

The capability-token model is closely related to the precondition/effect model of
classical planning. A transition's \texttt{requires} tokens resemble preconditions, while
\texttt{produces} declares potential outcomes rather than an unconditional state
update. This borrows the precondition/effect organization of
STRIPS~\cite{fikes_strips_1971} and its PDDL
descendants~\cite{mcdermott_pddl_1998,sarraute_automated_2013};
Section V of the main paper defines the separate enablement and observation-update relations.
\Cref{tab:pddl} summarizes the chosen observation semantics.

\textbf{Open world.} Classical planning assumes a closed world, in which any fact
absent from the current state is false. This is a convention for interpreting the
modeled state, not a claim that reconnaissance cannot reveal new facts.
SPELL instead interprets a missing \texttt{host\_alive} token as an outcome not
established in the current marking. It represents negative findings with explicit
tokens. The tokens
\texttt{exploit\_failed}, \texttt{host\_unreachable}, and
\texttt{vulnerability\_absent} are produced by tool runs that confirm a negative
outcome; they carry the same shape as their positive counterparts and are matched by
the same machinery. The mere absence of \texttt{exploit\_failed} never implies
success. Adaptation checks selected negative-token patterns against pending
requirements; this is not a complete conflict-resolution policy.

\textbf{Observation history and active marking.} A token records a past
observation, not a guarantee of current state. For example,
\tok{service\_identified:ssh:22:10.0.0.5} records a service finding; it does not
establish that SSH is still available. Retaining that evidence must be distinguished
from retaining it as an enabling condition. In the supplied implementation, the
token manager removes an active token when an incoming token matches a declared
negation peer on their shared parameters, retaining the displaced token in a
supersession log. Thus \texttt{host\_unreachable} can supersede
\texttt{host\_alive} for the same host. This is arrival-order replacement, not
selection of the most recent observation: timestamps are not compared, and missing
timestamps are assigned on insertion. Repeated tokens with the same category and
parameters merge metadata. The active marking is therefore not monotone, and the
store is not an immutable event record of every repeated observation.

This mechanism only covers declared negation peers. In particular,
\texttt{service\_identified} has no such peer; a subsequent unreachable-host or
closed-port token does not remove the service token through reverse dependency
invalidation. Nor does supersession alone invalidate every pending plan: phase
readiness reconstructs a marking from operator seeds and recorded phase outputs,
adding tokens without the manager's conflict-resolution pass. Earlier positive
observations can therefore reappear alongside later negatives. Its typed
enablement check and string fallback test structural satisfaction, not observation
age. These are limitations of the supplied implementation; the reported experiments
do not establish protection against stale state.

\textbf{Temporal validity and revalidation (proposed).} A temporal extension would
retain the evidence record while deriving a separate marking for action
enablement. For each state-dependent requirement, it would need a validity interval
measured from a trusted observation time, a declared conflict scope over the
relevant entity parameters, and a freshness threshold set for that requirement.
The latest comparable observation within a declared conflict set would govern;
conflicting ties or missing/untrusted times would leave the requirement unresolved
pending a new probe or recorded operator resolution. Expired evidence would be
unknown, not evidence of the opposite outcome. Progress markers such as scan
completion would remain historical facts, but would not certify current host or
service availability.

Immediately before dispatch, this proposed policy would recheck the bound
state-dependent requirements against that marking, hold the action if evidence
is stale or unresolved, and request a re-probe. A negative or changed finding would
require reconsidering dependent bindings and pending plan steps before resuming.
The check would also need coordination with concurrent updates and a defined
check-to-action interval; even a fresh probe cannot guarantee that an external
service remains available throughout execution. Observation-time ordering,
freshness thresholds, dependency invalidation, and this re-probe gate remain
unimplemented and unevaluated as an integrated policy. Metadata and operator
review hooks alone do not establish these semantics.

\section{Operational-memory schema and pipeline}
\subsection{Why a schema-driven property graph}

A property graph stores named attributes directly on relationships, which suits
operational records such as reachability observations with timestamps and provenance.
Resource Description Framework (RDF) represents data as subject--predicate--object
statements and also supports metadata about named graphs~\cite{w3c_rdf_primer_2014}.
We choose a property graph for its direct fit with the extraction and merge pipeline.
Extraction difficulty against an RDF implementation has not been evaluated.
The schema also specifies how to extract entities, ground facts against their source,
and prepare nodes for semantic retrieval.

\Cref{fig:ingest} shows the three-stage, schema-driven pipeline (extraction, ingestion, retrieval) inspired by ODKE+~\cite{khorshidi_odke_2025}. Extraction uses a command-selected parser when it produces domain entities,
with model-based extraction as a fallback in the normal pipeline; evaluation
can select parser-only or model-only operation. Both routes supply a structured
graph fragment, represented by the \texttt{Neo4jGraph} data type, whose nodes
are checked against schema constraints (type, range, pattern, and format) via
generated Pydantic models, using Python data-validation software. Such checks establish structural compliance, not
the truth of extracted facts. This facilitates the core design goal of avoiding interacting with the database until the final writes.

\subsection{Schema metalanguage}

The schema declares node and relationship types, property constraints, and
procedures for extraction, merging, repair, and retrieval. The Web Ontology Language
(OWL) defines logical axioms~\cite{w3c_owl_syntax_2012}. The Shapes Constraint
Language (SHACL) defines graph-validation constraints~\cite{noauthor_shapes_2017}.
Several schema constructs have related forms in these standards, but SPELL assigns
them operational behavior in its ingestion pipeline. Reusing standard engines
for applicable parts remains future work.

\begin{figure}[t]
  \centering
  \includegraphics[width=\columnwidth]{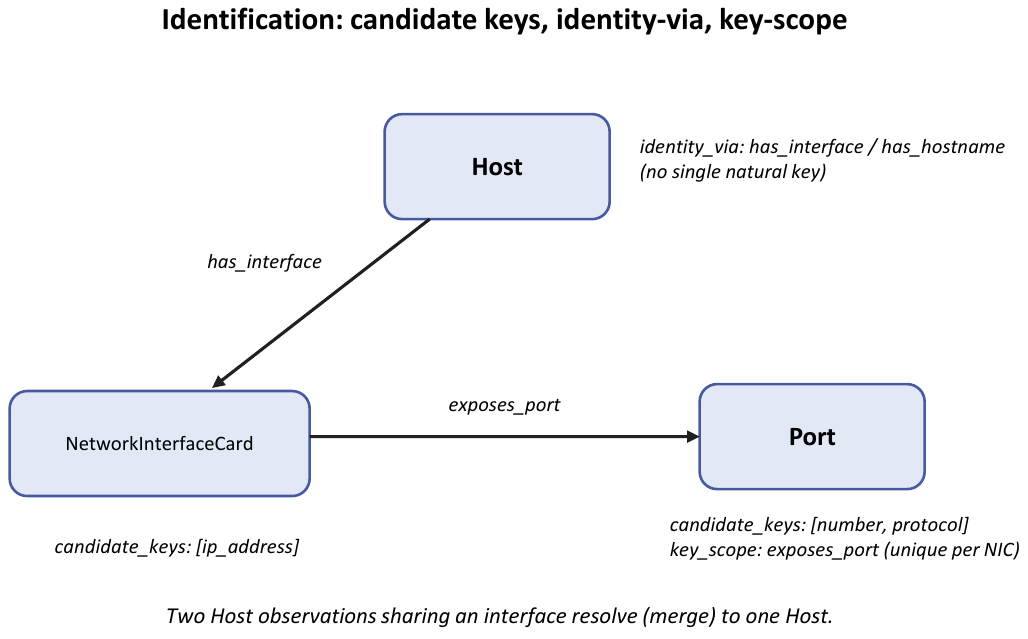}
  \caption{Operational-memory schema fragment and the three identification mechanisms.}
  \label{fig:schema}
\end{figure}

\paragraph{Entity resolution}
Identifying and deduplicating objects is a central problem when merging new observations, and several entities in this domain have no native primary keys. A \texttt{Host} has no single natural identifier; it may present multiple IP addresses across interfaces and several host names. The schema provides three composable identification mechanisms (\Cref{fig:schema}):
\begin{itemize}
  \item \textbf{\texttt{candidate\_keys}}: Property groups that jointly identify a
    node, with alternatives allowed (the first complete group present in the data
    wins). The writer uses that group as its merge key.
  \item \textbf{\texttt{identity\_via}}: A node may be identified by the targets of
    an identifying relationship. Two \texttt{Host} nodes that connect to the
    same interface are merged under this schema rule.
  \item \textbf{\texttt{key\_scope}}: A node's candidate keys are
    unique only within the scope of a specific inbound relationship, not globally.
    \texttt{Port} keys are unique per interface, which prevents 22/tcp on host~A
    from merging with 22/tcp on host~B when the scoping relationship is present.
    The writer matches the parent by its resolved database identifier.
\end{itemize}
OWL keys and inverse-functional properties can entail equality between individuals~\cite{w3c_owl_syntax_2012}.
They do not specify SPELL's first-complete-key selection or database merge policy.
Scoped merging is a choice of this implementation, not a limitation of RDF's data model.

\paragraph{Completeness and repair}
Three rule types add structure absent from the extracted fragment:
\begin{itemize}
  \item \textbf{\texttt{property\_chain\_axioms}}: A composition of relationships implies another relationship (e.g., \texttt{Host} $\xrightarrow{\text{has\_interface}}$ \texttt{NIC} $\xleftarrow{\text{resolves\_to}}$ \texttt{Hostname} implies \texttt{Host} $\xrightarrow{\text{has\_hostname}}$ \texttt{Hostname}). OWL also supports property-chain axioms~\cite{w3c_owl_syntax_2012}.
    SPELL materializes its declared chains as edges during repair.
  \item \textbf{\texttt{property\_value\_axioms}}: Custom predicates over
    property values can add a relationship. For example, \texttt{ip\_within\_cidr}
    tests whether an interface address falls in a network's CIDR range.
    After ingestion, the engine checks unlinked sources against targets,
    considering new nodes on either side. Sources already linked by the implied
    relationship type are skipped, so completion can depend on ingestion order.
    SHACL Advanced Features describes rules for inferring triples in a separate
    Working Group Note~\cite{w3c_shacl_af_2017}. SPELL uses its own predicate evaluator.
  \item \textbf{\texttt{required\_inbound}}: A rule for repairing missing inbound relationships.
    For the interface-to-host requirement, repair creates a parent and groups
    orphan interfaces with shared identity targets under one parent.
    OWL minimum cardinality constrains the number of related individuals~\cite{w3c_owl_syntax_2012}.
    SHACL's \texttt{minCount} checks the number of values~\cite{noauthor_shapes_2017}.
    Neither specifies this parent-creation and grouping policy.
\end{itemize}

\paragraph{Deterministic neighborhood embeddings}
A node type may declare an \texttt{embedding\_recipe} specifying how many
outgoing hops of its neighborhood to fold into its vector. A \texttt{Host} embeds
the properties of its interfaces, ports, and services, so semantic search over
hosts reflects what runs on them. When any node changes, the engine walks the recipe edges in reverse to recompute the embeddings of the affected recipe-bearing nodes. This shares its motivation with inductive neighborhood aggregation~\cite{hamilton_inductive_2017}
but is fully deterministic; the same neighborhood always yields the same text and
the same vector.

\subsection{Ingestion and deterministic merge}

\begin{figure*}[t]
  \centering
  \includegraphics[width=0.92\textwidth]{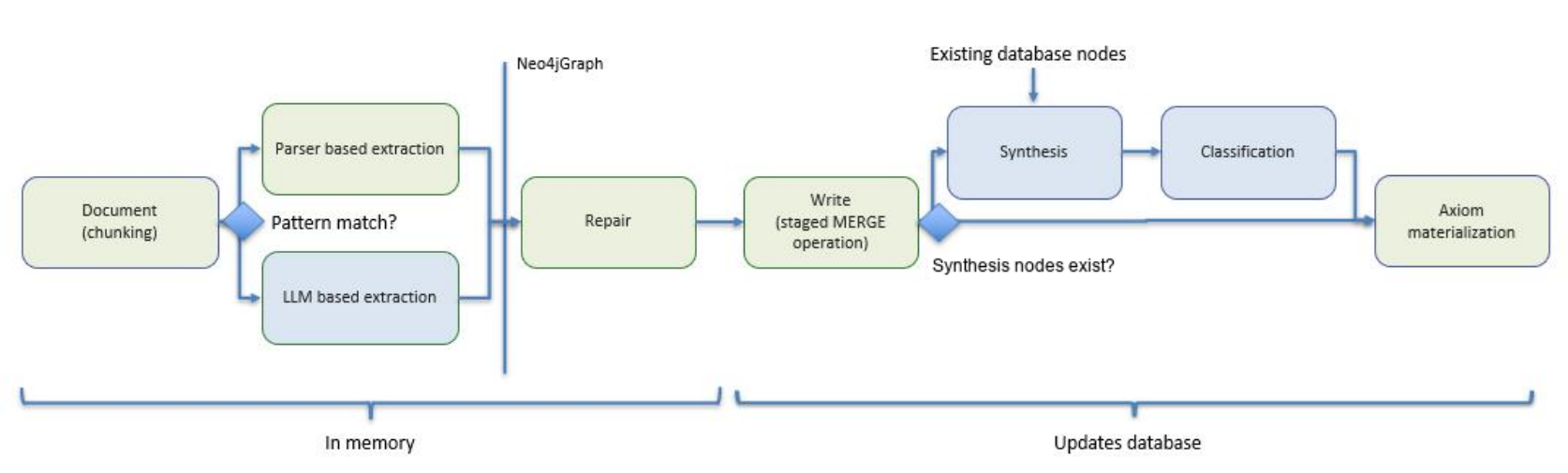}
  \caption{Ingestion pipeline overview. Blue boxes denote LLM-driven stages; green boxes denote deterministic stages. Extracted graph fragments are completed as far as possible in memory to reduce database round trips. The shared engine also supports the synthesis and classification stages shown here for static memory; those stages are outside this paper's evaluation.}
  \label{fig:ingest}
\end{figure*}

\Cref{fig:ingest} shows the pipeline. A \texttt{Document} node anchors provenance.
Extraction uses a pattern parser when one applies and the LLM extractor otherwise.
The interface between extraction and ingestion is a plain Neo4j graph
fragment, so both paths share everything downstream. Extracted property values are
validated against schema constraints (type, range, pattern, enum, format) via
generated Pydantic models. High-risk node and relationship types (e.g.,
\texttt{Credential}, \texttt{grants\_access\_to}) carry a grounding template
whose natural-language assertion is verified against the source by an extra LLM
call. Ungroundable facts are discarded. A repair pass brings the in-memory
graph into schema compliance (key-scope cloning, \texttt{required\_inbound} repair,
property-chain materialization), after which a staged, \texttt{MERGE}-based write
deduplicates. Candidate keys merge keyed nodes, key-scope children merge within
their parent, and a pass using APOC, Neo4j's procedure library, merges \texttt{identity\_via} clusters that share
identifying targets. Embeddings and indices update last.

\subsection{Retrieval and graph algorithms over memory}

The accumulated graph is exposed to LLM agents as tools served over the Model Context Protocol (MCP). Precise lookups use Cypher, Neo4j's graph query language, to find a host by address and list its services. Broad or semantic queries use the vector and full-text indices with hybrid search combining vector similarity and BM25 lexical ranking. Beyond lookup, operational memory provides specialized graph analysis tools such as \texttt{analyze\_attack\_path}, which walks edges to determine reachability from a scanning host to targets. This reachability product is consumed by the planner as capability tokens, which Section VII of the main paper makes explicit.
\section{Evaluation details}
\subsection{Historical planning corpus}
The 19 cases contain six reconnaissance/vulnerability goals, eight
user/root/admin/SYSTEM-access goals, two credential-recovery goals, one local-user
discovery goal and two negative probes: persistence and bare session establishment.
Service identification starts from a target-network seed; credentialed user access
adds username and credential seeds. The comparison used in the main paper has
17 nonempty and two empty references. An earlier report has 16 and three;
goal definitions differ and the reports must not be pooled. In the SPELL GitHub repository~\cite{spell_github}, \path{spell/tests/agents/planning_ablation}
contains the case definitions and catalog checks. Under
\path{spell/tests/results/planning_ablation}, the \texttt{config\_temp00\_v2}
and \texttt{config\_temp00} directories contain the later and earlier reports,
respectively.

\subsection{Goal-extraction details}
The curated report gives 45\% recall for \texttt{access\_obtained\_user} and
100\% for root and administrator access on their respective cases. In the
synthetic report, implicit phrasing has 72\% F1 and distractor phrasing 91\%.
Repeated outputs have 89--97\% modal-share consistency. Expected labels are
template-derived or hand-authored; no independent adjudication record is supplied.

\subsection{Evaluation materials}
The cases, contracts and recorded results for Table IV are in
\path{spell/evaluation/typed}.
The June access-control summaries and the terminal log for the vm2 case in
Section III-B are under \path{spell/tests/results/runs}. These records document
historical runs for which the exact code, model and container configurations
are unknown. For Table V, \path{graphdb/results/op_mem_ingestion} contains
per-model extraction results and the aggregate report. The saved outputs support
inspection of the reported scores. They do not independently validate the
reference graphs.

\bibliographystyle{IEEEtran}
\bibliography{references}